\documentclass[aps,prl,twocolumn,10pt,superscriptaddress,nofootinbib,longbibliography,floatfix,raggedbottom,balancelastpage]{revtex4-1}
\usepackage{amssymb,amsmath,color}
\pdfoutput=1
\usepackage{graphicx}
\usepackage{hyperref}
\allowdisplaybreaks
\usepackage{braket}
\usepackage{bm}
\usepackage[normalem]{ulem}
\hypersetup{colorlinks=true,linkcolor=blue,citecolor=blue,urlcolor=blue,pdftitle={...},pdfauthor={...}}
\newcommand{\tr}{\operatorname{tr}}
\newcommand{\SU}{\mathrm{SU}}
\graphicspath{{figures/}}
\makeatletter\@booleantrue\acknowledgments@sw\makeatother
\begin{document}
\raggedbottom
\title{Detectors are All You Need: \\
Strings and Solitons in Two-Dimensional Gauge Theories}
\author{Ross Dempsey}
\email{srossd@mit.edu}
\affiliation{MIT Center for Theoretical Physics---A Leinweber Institute, Cambridge, MA 02139, USA}
\author{Kyle Lee}
\email{kyle@anl.gov}
\affiliation{High Energy Physics Division, Argonne National Laboratory, Lemont, IL, USA}
\begin{abstract}
What can an observer learn about confinement and screening in a
 quantum field theory from the energy and charge reaching asymptotic detectors? We address this question in $(1+1)$-dimensional gauge theories---the Schwinger model and two non-abelian examples---using real-time tensor-network simulations. The energy arriving after inserting a pair of external charges reveals the string tension between them, and its vanishing when the charges are screened. The charge flowing through a distant detector after a local kick of the vacuum reveals soliton states at a first-order phase transition.
\end{abstract}
\maketitle
 
\section{Introduction}
A collider turns microscopic quantum dynamics into measurable patterns of energy and charge. Detector operators package these patterns into field-theoretic observables, connecting the particles recorded in an experiment to the dynamics that produced them~\cite{Hofman:2008ar}. In quantum chromodynamics (QCD), energy correlators measured in real collider data~\cite{CMS:2024mlf,ALICE:2024dfl,STAR:2025jut,ALICE:2025igw,Electron-PositronAlliance:2025fhk,LHCb:2026bod,CMS:2025ydi,ALICE:2026giw,ALICE:2026zyx,STARCollaboration:2026kaa} resolve the transition from short-distance quarks and gluons to hadrons, so that confinement itself leaves an imprint on an asymptotic observable~\cite{Komiske:2022enw,Lee:2025okn,Moult:2025nhu,Kang:2025zto,Guo:2025zwb,Chang:2025kgq}. This opens a broader question: \emph{How can an observer study the confining dynamics of a quantum field theory from its outgoing signals?}
 
In this \emph{Letter}, we will address this question in a universe with only one spatial dimension. We will study confinement for both probe charges (bound by confining strings) and dynamical charges (which arise as deconfined solitons). These phenomena are closely tied to generalized symmetries \cite{Gaiotto:2014kfa}, their 't Hooft anomalies~\cite{Honda:2022edn,Komargodski:2020mxz}, discrete chiral symmetry breaking \cite{Cherman:2019hbq}, and more; yet, an observer only has two directions in which to collect flux. Nevertheless, we use real-time lattice simulations to show that, with appropriate initial conditions and detector setups, an observer can robustly detect the presence or absence of confinement.
 
We will study both abelian and non-abelian gauge theories. For the former, we focus on the Schwinger model~\cite{Schwinger:1962tp,Coleman:1975pw,Coleman:1976uz}; for the latter, we take the gauge group to be $\SU(2)$, and then consider matter in the $\mathbf{3}$ irrep (giving adjoint QCD$_2$, which is gapped when the fermions are massless~\cite{Kutasov:1994xq,Gross:1995bp}) or the $\mathbf{5}$ irrep (also giving a gapped theory~\cite{Delmastro:2021otj}).
 
We show that real-time tensor-network simulations of lattice gauge theories (Appendix~\ref{app:lattice}), in concert with the detector operators of collider physics, allow us to carry out simulated experiments that test whether probe or dynamical charges are screened. In the case of external probes, which act as fixed domain walls between different flux tube sectors \cite{Honda:2022edn,Komargodski:2020mxz}, we quench with the probes and then measure the outgoing energy to infer the string tension between them (Fig.~\ref{fig:tension}). In the charge-$2$ Schwinger model and adjoint $\SU(2)$, this tension vanishes at zero fermion mass due to a mixed 't Hooft anomaly between discrete chiral (zero-form) and center (one-form) symmetries~\cite{Cherman:2019hbq,Komargodski:2020mxz}. In the case of dynamical charges, which enter the spectrum as solitons when two or more vacua become degenerate, we excite a ground state and then use detectors to test whether any charged asymptotic states were created (Fig.~\ref{fig:walls}(a,b)). In the Schwinger model, such vacuum degeneracy occurs due to spontaneous breaking of charge conjugation symmetry \cite{Coleman:1976uz,Byrnes:2002nv}; in the $\SU(2)+\mathbf{5}$ theory, it occurs due to spontaneous breaking of non-invertible symmetry \cite{Cordova:2024vsq,Cordova:2024nux}. Our detector setups are sensitive to both cases. Finally, we show that a smeared charge detector reads the fractional charge of a single soliton sharply (Sec.~\ref{sec:fraction}, Fig.~\ref{fig:walls}(c)).
 
\section{Detectors and experiments}\label{sec:detectors}
 
\subsection{Detectors}
For any conserved current $J^\mu$, the outgoing flux to the right or to the left of the source is measured by a detector placed at $x=\pm r$ outside it. We define the finite detectors
\begin{equation}
 \mathcal{D}_{R/L}(r,T)=\pm\int_{0}^{T}dt\,J^1(\pm r,t),
 \label{eq:det}
\end{equation}
with $R/L$ corresponding to $+/-$. The asymptotic detectors are given by limits
\begin{equation}
 \mathcal D_{R/L}=\lim_{r\to\infty}\lim_{T\to\infty}\mathcal D_{R/L}(r,T).
 \label{eq:detector-limit}
\end{equation}
The energy current $J^\mu=T^{0\mu}$ gives the energy detectors $\mathcal{D}_{\mathcal{E},R/L}$, and a U(1) current $j^\mu$ gives the charge detectors $\mathcal{D}_{\mathcal{Q},R/L}$; these are the one-dimensional versions of the energy and charge flow operators of collider physics~\cite{Hofman:2008ar}. The inner limit collects everything that crosses a detector, including slow massive particles; the outer limit then keeps only flux that escapes to long distances. (Note the importance of the order of limits; if the limits were taken in the opposite order, the quantity would vanish by causality.) On the lattice the detectors are built from the conserved lattice currents of Appendix~\ref{app:lattice}.

\subsection{Two experiments}
\label{subsec:exp}
 
We design two simulated experiments to probe the confinement of external and dynamical charges, respectively.
 
The first experiment measures a string tension using energy flow. We perform it in the charge-2 Schwinger model (dynamical charge $q=2$) and in adjoint QCD$_2$ with gauge group $\SU(2)$. Both theories have two superselection sectors, labeled 0 and 1, with vacua $\ket{\Omega_0}$ and $\ket{\Omega_1}$ and energy densities $\varepsilon_0$ and $\varepsilon_1$. Sector 0 is trivial; sector 1 has charges $\pm1$ at $\pm\infty$ in the Schwinger model and fundamental charges at $\pm\infty$ in adjoint $\SU(2)$. In the Schwinger model we take $m<m_c\approx0.333gq$, below which sector 1 has a unique, charge-conjugation-invariant vacuum~\cite{Coleman:1976uz,Byrnes:2002nv}. For $m>0$, $\varepsilon_1$ exceeds $\varepsilon_0$, so the flux tube of sector 1, which separates charges at $\pm\infty$, has a tension
\begin{equation}
    \sigma \equiv \varepsilon_1 - \varepsilon_0\,.
    \label{eq:sigma-def}
\end{equation}
At $m=0$, $\varepsilon_0=\varepsilon_1$ in both theories as a consequence of a mixed 't Hooft anomaly~\cite{Honda:2022edn,Komargodski:2020mxz} (Sec.~\ref{sec:probe_tension}).
 
To measure $\sigma$ using energy flow, we take $\ket{\Omega_1}$ and then, at $t = 0$, insert static probes: charges $+Q=1$ at $x = +L/2$ and $-Q=-1$ at $x = -L/2$ in the Schwinger model, and a fundamental pair at the same points in adjoint $\SU(2)$. The probes thus remove a segment of length $L$ of the sector-1 flux tube \cite{Honda:2021ovk}, and the detectors collect the energy this releases (Sec.~\ref{sec:balance}). The probes add a field of $-Q$ between them, so the Hamiltonian after the quench is
\begin{equation}
 H_\text{quench}(L)=H-g^2Q\int_{-L/2}^{L/2}dx\,E(x)+\frac{g^2Q^2L}{2}.
 \label{eq:probe-ham}
\end{equation}
At $t=0$ the state is still $\ket{\Omega_1}$, and for $t>0$ it evolves with the quenched Hamiltonian,
\begin{equation}
 \ket{\Psi(L;t)}=e^{-iH_\text{quench}(L)\,t}\,\ket{\Omega_1},\qquad t\ge0.
 \label{eq:probe-state}
\end{equation}
The energy injected by the quench is conserved for $t>0$; in the Schwinger model it is
\begin{equation}
 \mathcal{E}_{\rm in}(L)=\braket{\Omega_1|H_\text{quench}(L)-H|\Omega_1}=\frac{g^2Q^2L}{2},
 \label{eq:ein}
\end{equation}
since $\braket{\Omega_1|E(x)|\Omega_1}=0$ (because charge conjugation maps $E\to-E$ and is unbroken for $m<m_c$). In adjoint $\SU(2)$, the quadratic Casimir $3/4$ of the fundamental replaces $Q^2$, so that $\mathcal{E}_{\rm in}(L)=3g^2L/8$. We measure how much of this injected energy flows outwards (Sec.~\ref{sec:balance}). Since $\mathcal{E}_{\rm in}(L)$ is known, the string tension can then be read off from the energy detectors alone (Sec.~\ref{sec:probe_tension}):
\begin{equation}
 \sigma=\lim_{L\to\infty}\frac{d}{dL}\Big[\langle\mathcal{D}_{\mathcal{E},L}+\mathcal{D}_{\mathcal{E},R}\rangle_{\Psi(L)}-\mathcal{E}_{\rm in}(L)\Big],
 \label{eq:sigma-det}
\end{equation}
with the detector limit of Eq.~\eqref{eq:detector-limit} taken first. This holds provided the energy left near the probes stays bounded as $L$ grows (see Appendix~\ref{app:convergence}).
 
The second experiment searches for deconfined dynamical charges, using a localized excitation created by a local operator, akin to a collider event. In the case of the Schwinger model, we set the dynamical charge to $q = 1$, and start in a vacuum state. We then act with a kick $\mathcal{O}_K$ formed from the spatial vector current, so that for $t>0$ the kicked state $\ket{\Psi_K(t)}$ is given by
\begin{equation}
 \ket{\Psi_K(t)} = e^{-iHt}\,\mathcal{O}_K[f]|\Omega\rangle,\quad
 \mathcal{O}_K[f] = \int dx\,f(x)\,j_V^1(x).
 \label{eq:kick-state}
\end{equation}
Here $f=\mathcal N\,e^{-x^2/2w^2}$ is a Gaussian profile centered at the origin with width $w = 1/g$, with $\mathcal N$ fixed so that $\mathcal{O}_K[f]\ket{\Omega}$ has unit norm. Since $q\,j_V^1=-\partial_tE$, the kick couples to the electric field, and at $\theta=\pi$ it creates the charged domain walls studied in Sec.~\ref{sec:solitons}.
 
In the case of the $\SU(2)+\bm{5}$ theory, there is no vector current, so in place of $\mathcal{O}_K[f]$ we use a Wilson line operator $\mathcal{W}_{\bm 3}$, given in Eq.~\eqref{eq:wilson} of Appendix~\ref{app:lattice}.
 
\begin{figure*}[t]
 \centering
\includegraphics[width=\linewidth]{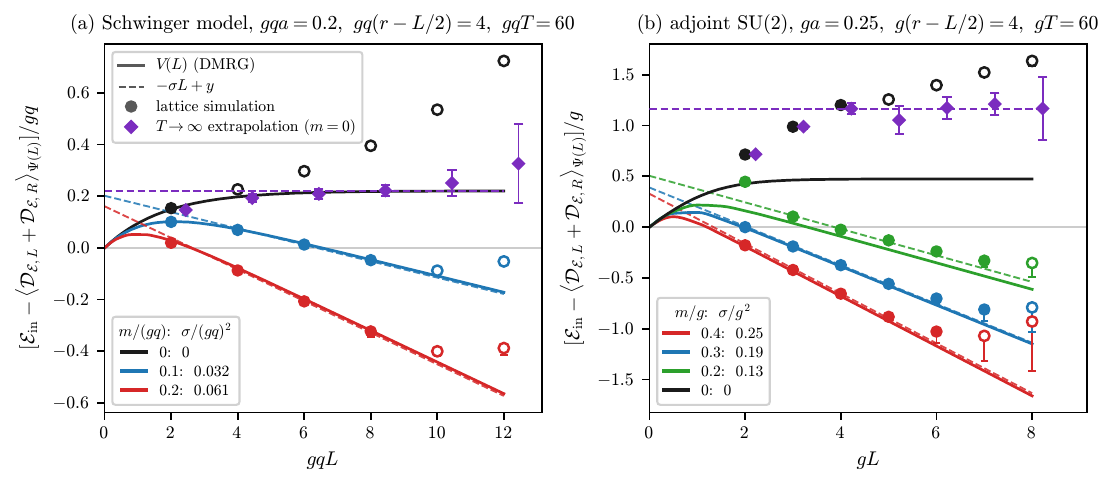}
\caption{The readout $\mathcal{E}_{\rm in}-\langle\mathcal{D}_{\mathcal{E},L}+\mathcal{D}_{\mathcal{E},R}\rangle_{\Psi(L)}$ (colored points) compared with $V(L)$ from DMRG (colored lines), in (a)~the Schwinger model with $Q=1$, $q = 2$ and (b)~adjoint $\SU(2)$ with fundamental probes inserted within the $\ket{\Omega_1}$ vacuum. Filled points changed by less than $2\%$ over the last $10/(gq)$ or $10/g$; open points are still changing. Purple diamonds are $T\to\infty$ extrapolations of the $m=0$ readouts, shifted slightly to the right for clarity. Error bars are one-sided truncation errors on the points and extrapolation errors on the diamonds. Dashed lines are $-\sigma L+y$ with $\sigma=\sigma_{\rm DMRG}$ (legend) and fitted $y$; their offset from $V(L)$ estimates $\mathcal{E}_{\rm trap}$ (Appendix~\ref{app:convergence}).}
 \label{fig:tension}
\end{figure*}
\section{String tension from energy flow}\label{sec:probe_tension}
 
\subsection{Energy balance}\label{sec:balance}
 
Let $\mathcal{E}_\text{gs}(\cdot)$ denote the ground-state energy of a Hamiltonian (in this section, always taken in the nontrivial flux tube sector). The static potential of a probe pair held at separation $L$ is
\begin{equation}
 V(L)=\mathcal{E}_{\rm gs}\big(H_\text{quench}(L)\big)-\mathcal{E}_{\rm gs}(H).
 \label{eq:static}
\end{equation}
Since $\mathcal{E}_{\rm gs}(H)=\braket{\Omega_1|H|\Omega_1}$, $V(L)$ and $\mathcal{E}_{\rm in}(L)$ (defined in Eq.~\eqref{eq:ein}) are measured relative to the same energy level.
 
Between the probes, we are in the trivial flux tube sector. Therefore, at large separation $L$,
\begin{equation}
 V(L)=-\sigma L+2\mathcal{E}_{\rm end}+O\big(e^{-M_0L}\big),\qquad \sigma\equiv\varepsilon_1-\varepsilon_0,
 \label{eq:VlargeL}
\end{equation}
where $\mathcal{E}_{\rm end}$ is the energy of one probe dressed by its screening cloud, and $M_0$ is the mass gap of the sector between the probes, with the last term capturing the interaction between the screening clouds.
 
The potential $V(L)$ is related to the energy that flows out through asymptotic detectors. Indeed, the quench injects some energy $\mathcal{E}_\text{in}(L)$, and some of this energy will flow out to infinity while the rest remains in the vicinity of the probe charges. We can express this as
\begin{equation}
 \mathcal{E}_{\rm in}(L)-\langle\mathcal{D}_{\mathcal{E},L}+\mathcal{D}_{\mathcal{E},R}\rangle_{\Psi(L)}=V(L)+\mathcal{E}_{\rm trap}(L),
 \label{eq:balance}
\end{equation}
where $V(L)$ is the ground-state contribution to the energy left
behind, and $\mathcal{E}_{\rm trap}(L)\ge0$ is the excess energy
remaining in excitations bound to the probes.
 
We have chosen a configuration with $\ket{\Omega_0}$ between the probes and $\ket{\Omega_1}$ outside it in order to mitigate the large-$L$ behavior of $\mathcal{E}_\text{trap}(L)$. With this configuration, excitations between the probes can propagate to the exterior, so that the only remaining trapped energy is near the probes (Appendix~\ref{app:convergence}) and $\mathcal{E}_\text{trap}(L)$ becomes $\mathcal{O}(1)$ instead of $\mathcal{O}(L)$. This allows us to infer the string tension $\sigma$ in Eq.~\eqref{eq:VlargeL} from energy detector measurements.
 
Moreover, when $L$ is large enough that $\mathcal{E}_{\rm trap}(L)$ has nearly reached its limiting value, Eqs.~\eqref{eq:VlargeL} and~\eqref{eq:balance} tell us that the readout $\mathcal{E}_{\rm in}(L)-\langle\mathcal{D}_{\mathcal{E},L}+\mathcal{D}_{\mathcal{E},R}\rangle_{\Psi(L)}$ equals $-\sigma L$ up to an $L$-independent constant. Thus, the string tension can be measured by a Lorentzian observer using only energy detectors, as in Eq.~\eqref{eq:sigma-det}.
 
\subsection{Results}
 
In Figure~\ref{fig:tension}, we perform real-time evolution of $\Psi(L)$ for different separations $L$, and plot the difference $\mathcal{E}_{\rm in}(L)-\langle\mathcal{D}_{\mathcal{E},L}+\mathcal{D}_{\mathcal{E},R}\rangle_{\Psi(L)}$. In practice, we cannot take the true detector limit of Eq.~\eqref{eq:detector-limit} in a lattice simulation, so the detectors are placed at a finite, large distance from the probes and integrated up to a large time.
 
We also use density-matrix renormalization group (DMRG) to calculate $V(L)$ in both theories from Eq.~\eqref{eq:static} (calculated at the same lattice spacing at which we perform the simulations). This gives the expected value of the difference we plot, up to $\mathcal{E}_\text{trap}(L)$. Comparing with Eq.~\eqref{eq:sigma-def}, the potential curves clearly show the vanishing of the string tension at $m = 0$ and a nonzero string tension at $m>0$.
 
For the Schwinger model, the detector points closely follow $V(L)$ wherever they are converged in the time cutoff. This indicates that $\mathcal{E}_\text{trap}(L)$ is negligible for the masses we plot at $gqL \geq 2$; all appreciable deviation from $V(L)$ can be attributed to the time cutoff. In $\SU(2)$ adjoint QCD$_2$, we do see evidence for $\mathcal{E}_\text{trap}(L)$ at $m/g = 0.2$ approaching a nonzero constant, but still we can read off the string tension with $\sim 10\%$ accuracy. At $m/g = 0$, we see a much larger contribution from $\mathcal{E}_\text{trap}(L)$. For the nonzero masses, fitting the slope as well as the offset to the filled points on the linear part of $V(L)$ gives tensions $3$--$11\%$ below $\sigma_{\rm DMRG}$ at the end of the runs, since more energy is still to arrive at larger $L$, and consistent with $\sigma_{\rm DMRG}$ after extrapolation to $T\to\infty$ (Table~\ref{tab:sigma} in Appendix~\ref{app:convergence}).
 
At $m=0$, the finite-time readouts have not yet converged at large $L$ in both theories (open points in Fig.~\ref{fig:tension}). Motivated by the $1/T$ tail of the
uncollected energy in the exact Schwinger solution (\hyperref[sec:endmatter]{End Matter}), we fit each record to
$R_\infty+B/T$ over $30\le gqT\le60$ or $30\le gT\le60$, respectively.  The extrapolated readouts (purple in Fig.~\ref{fig:tension}) agree with the saturated $V(L)$ in the Schwinger model and have an
$L$-independent offset above $V(L)$ in adjoint $\SU(2)$ over $gL=4$--8,
consistent with energy trapped near the probes. Within extrapolation errors, both large-$L$ slopes are consistent with
$\sigma=0$ (Table~\ref{tab:sigma}), giving a real-time manifestation of the predictions from mixed anomalies \cite{Komargodski:2020mxz}. For small $|m|$, the tension grows linearly as $\sigma\simeq2|m|\,|\langle\bar\psi\psi\rangle|$ (with the bilinear traced over color in the adjoint case)~\cite{Coleman:1975pw,Hamer:1982mx,Gross:1995bp,Dempsey:2025wia}.

\section{Solitons from escaping charge}\label{sec:solitons}
 
\subsection{Schwinger model}\label{sec:charge_schwinger}
 
At $\theta=\pi$ and $m>m_c$, the Schwinger model spontaneously breaks charge conjugation and has two degenerate charge-conjugate vacua $\ket{v_\pm}$ with electric field expectation values $\langle E\rangle_{v_\pm}\equiv\pm|\langle E\rangle_{\rm vac}|$~\cite{Coleman:1976uz,Byrnes:2002nv,Dempsey:2025wia}. Its Hilbert space contains a soliton sector, consisting of states interpolating from one vacuum to the other.
 
We can use Gauss's law to define the charge of a soliton as the difference between the electric field far to the right and the electric field far to the left. In a one-soliton state, the charge expectation value is~\cite{Dempsey:2026yut}
\begin{equation}
\langle Q_\text{sol}\rangle =\langle E\rangle_{\rm right}-\langle E\rangle_{\rm left},\qquad
 |\langle Q_\text{sol}\rangle|=2|\langle E\rangle_{\rm vac}|.
 \label{eq:kink-charge}
\end{equation}
Here $\langle E\rangle_{\rm left/right}$ denote the vacuum electric-field expectation values far to the left and right of the soliton.
This charge is fractional, $0<|\langle Q_\text{sol}\rangle|<1$, because the background electric field of $\pm 1/2$ is partially screened by the vacuum, by an amount that depends on $m/g$. See Sec.~\ref{sec:fraction} for more on the soliton charge from a detector perspective.
 
Now, consider starting in one of the vacua, and acting with an operator supported in some compact region. This action will add energy $\mathcal{E}_{\rm kick}\equiv \langle\Psi_K| H |\Psi_K\rangle - \langle \Omega| H |\Omega\rangle$ to the system as described in Sec.~\ref{subsec:exp}, and generically it will give the region some overlap with the other vacuum. Since the vacua are degenerate, a configuration in which we have, say, $\ket{v_-}$ outside the region and $\ket{v_+}$ inside the region has an energy independent of the length of the region; its energy is localized in the soliton-antisoliton pair at the boundaries of the region. Thus, it is possible for this pair to move outwards indefinitely.
 
\begin{figure*}[t]
 \centering
 \includegraphics[width=0.32\linewidth]{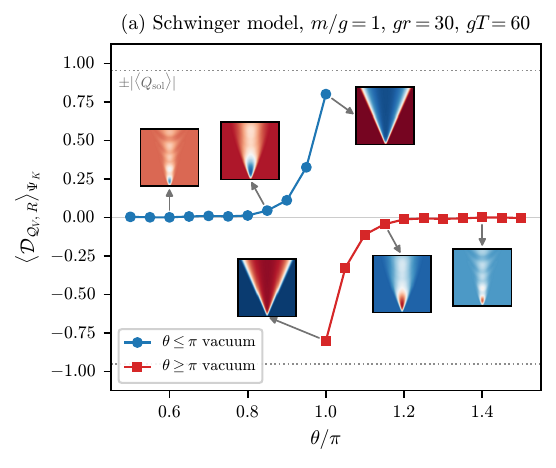}\hfill
 \includegraphics[width=0.32\linewidth]{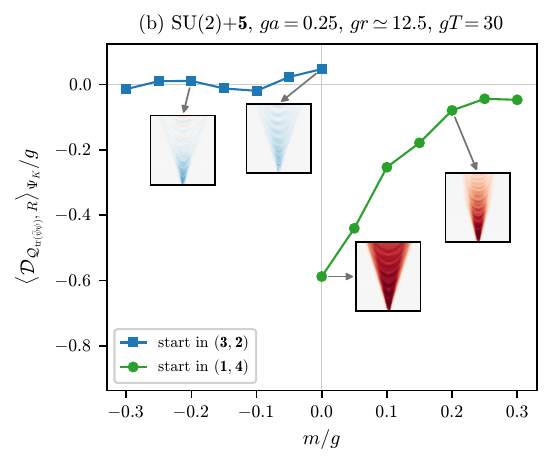}\hfill
 \includegraphics[width=0.32\linewidth]{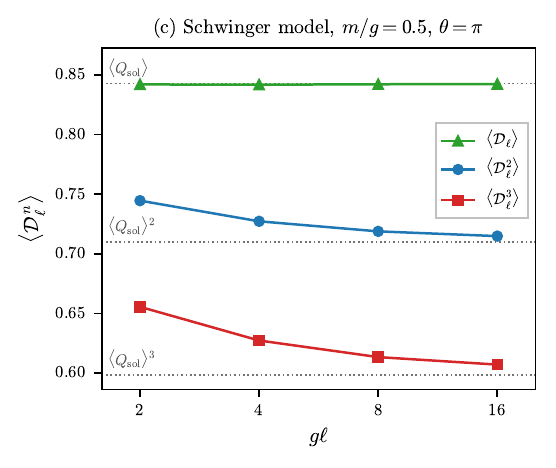}
  \caption{(a)~The escaping charge $\mathcal{D}_{\mathcal{Q}_V,R}$ after the current kick in the Schwinger model at $m/g=1$ as a function of $\theta$, for a detector placed at $gr=30$ and integrated up to $gT=60$. (b)~The topological detector of Eq.~\eqref{eq:wall-det} measured in the $\SU(2)+\mathbf{5}$ theory after a Wilson line kick, plotted as a function of the fermion mass. Insets show $\langle E\rangle$ in (a) and the vacuum-subtracted $\langle\tr(\bar\psi\psi)\rangle$ in (b) over space (horizontal) and time (upward) at the marked points. (c)~The first three moments of the smeared charge detector Eq.~\eqref{eq:app-charge-smeared}, as functions of the smearing width $\ell$, for a single soliton crossing the detector at $\theta=\pi$ and $m/g=0.5$ (with lattice spacing $ga=0.4$). The dotted lines mark $\langle Q_\text{sol}\rangle$, $\langle Q_\text{sol}\rangle^2$, and $\langle Q_\text{sol}\rangle^3$.}
 \label{fig:walls}
\end{figure*}
By contrast, consider what happens if we detune $\theta$ to $\pi \pm \delta\theta$. Then we have a single true vacuum, and when we act with the operator, we can create a bubble of the false vacuum with slightly higher energy \cite{Milsted:2020jmf,Lagnese:2021grb}. That bubble can expand outwards for some time, but eventually its length becomes large enough that the energy of the false vacuum region is comparable with the energy we inserted, and so its expansion must cease. Quantitatively, to leading order in $\delta\theta$, the splitting in the energy density between vacua is $\frac{g^2}{2\pi}|\langle Q_\text{sol}\rangle|\,\delta\theta$, so the maximum length scale $L_\text{max}$ of the bubble scales with the injected energy $\mathcal{E}_\text{kick}$ as
\begin{equation}\label{eq:schwinger_lmax}
 L_\text{max} \approx \frac{\mathcal{E}_\text{kick} - 2M_\text{sol}}{\sigma},\qquad \text{with }\sigma = \frac{g^2}{2\pi}|\langle Q_\text{sol}\rangle|\,\delta\theta.
\end{equation}
Here $M_\text{sol}$ and $\langle Q_\text{sol}\rangle$ are the soliton mass and charge at $\theta=\pi$, used to approximate the wall rest energy and charge at small detuning $\delta\theta$.
 
For different values of $\theta$, we can evaluate the charge detector $\mathcal{D}_{\mathcal{Q}_V}(r,T)$ of Eq.~\eqref{eq:det}. At finite $r$ and $T$, the detector can record outgoing solitons at $\theta=\pi$ or a transient false-vacuum bubble at $\theta\ne\pi$. If, however, we take the detector limit of Eq.~\eqref{eq:detector-limit}, then the false vacuum bubble is inconsequential: the only asymptotic charge signal comes from deconfined solitons at $\theta = \pi$.

\subsection{$\SU(2)+\mathbf{5}$}\label{sec:charge_nonabelian}
 
We now turn to a non-abelian example, an $\SU(2)$ gauge theory with coupling $g$ and fermions of mass $m$ in the five-dimensional spin-2 representation. This theory is gapped when $m = 0$ \cite{Kutasov:1994xq,Delmastro:2021otj}, and in its trivial flux tube sector, it has two degenerate vacua \cite{Dempsey:2026hlf,Cordova:2024nux}. Non-invertible symmetry constrains the particle-soliton multiplets~\cite{Cordova:2024nux}. The lattice particle spectrum is consistent with a lightest multiplet at mass $\approx 1.7g$~\cite{Dempsey:2026hlf}.
 
The vacuum degeneracy at $m = 0$ corresponds to a first-order phase transition associated with the spontaneous breaking of non-invertible symmetry \cite{Cordova:2024nux,Cordova:2024vsq}. Thus, this theory gives us a non-invertible analog of what happened with the $\mathbb{Z}_2$ charge conjugation symmetry in the Schwinger model.
 
To construct a suitable detector, we can start from any local operator $\mathcal{O}$ that has different expectation values in the two degenerate vacua, labeled $(\bm{1},\bm{4})$ and $(\bm{3},\bm{2})$ following \cite{Dempsey:2026hlf}. A straightforward choice is the mass operator, $\tr(\bar\psi \psi)$ (see Appendix~\ref{app:lattice})~\cite{Cordova:2024nux,Dempsey:2026hlf}. From this we can define a topological current,
\begin{equation}
    j^\mu_{\mathcal{O}} \equiv \epsilon^{\mu\nu}\partial_\nu \mathcal{O},
 \label{eq:wall-current}
\end{equation}
which is manifestly conserved. A detector $\mathcal{D}_{\mathcal{Q}_O}$ built from this current measures the change in the expectation value of $\mathcal{O}$:
\begin{equation}
 \langle\mathcal{D}_{\mathcal{Q}_O,R}(r,T)\rangle= \langle \mathcal{O}(r,0)-\mathcal{O}(r,T)\rangle.
 \label{eq:wall-det}
\end{equation}
In the detector limit of Eq.~\eqref{eq:detector-limit}, this detector can be nonzero only at $m = 0$, when a soliton-antisoliton pair can escape. At finite $r$ and $T$, false vacuum bubbles can give a transient readout even for $m\neq 0$; by Eq.~\eqref{eq:wall-det}, it vanishes if the initial condensate at the detector is restored. The maximum bubble length can be estimated by Eq.~\eqref{eq:schwinger_lmax}, with the denominator replaced by the leading small-mass energy splitting between the two vacua of the $p=0$ sector for $\mathcal{O} = \tr(\bar\psi \psi)$ as
\begin{equation}\label{eq:mass_tension}
    \sigma = \left|m \left(\langle \tr(\bar\psi \psi)\rangle_{(\bm{1},\bm{4})}-\langle \tr(\bar\psi \psi)\rangle_{(\bm{3},\bm{2})}\right)\right|,
\end{equation}
with the condensates evaluated at $m=0$.

\subsection{Vacuum-kick results}
 
In Fig.~\ref{fig:walls}, we perform the vacuum-kick experiment in the Schwinger model at $m/g = 1$ for several values of $\theta$, and in the $\SU(2)+\bm{5}$ theory in the $p=0$ flux tube sector at several values of $m/g$, starting from either the $(\bm{1},\bm{4})$ or the $(\bm{3},\bm{2})$ vacuum. In both cases, we see that a detector integral is peaked in the vicinity of the point where deconfined solitons appear ($\theta=\pi$ or $m/g=0$, respectively).
 
In the Schwinger model (Fig.~\ref{fig:walls}(a)), for $\theta \leq \pi$, we start in a vacuum with positive electric field expectation value. When $\theta$ is strictly less than $\pi$, there are no charged asymptotic states, and so an asymptotic charge detector would have zero expectation value. However, on the lattice, our detector is positioned at $gr=30$. Each wall of the bubble travels at most $L_\text{max}/2$, so comparing with Eq.~\eqref{eq:schwinger_lmax}, and using  $\mathcal{E}_\text{kick} \approx 3.1g$, $M_\text{sol} \approx 0.85g$, and $|\langle Q_\text{sol}\rangle| \approx 0.95$, we expect a false-vacuum bubble to reach the detector only for $|\delta\theta| \lesssim 0.05\pi$, consistent with what we see in the figure. As we take the detectors further away from the source, the detector readout will become more sharply peaked at $\theta=\pi$. 
 
Our lattice detectors also differ from true asymptotic detectors by their time cutoff, in this case $gT=60$. The consequence is that any slow-moving solitons (i.e., with speed less than $gr/gT=1/2$) created by the kick will not yet have been collected. The kicked state has no overlap with the vacuum, since $\langle\Omega|j_V^1|\Omega\rangle=0$, and at $\theta=\pi$ the only states below the four-soliton threshold are soliton-antisoliton pairs. The mean energy $\mathcal{E}_\text{kick}$ lies below $4M_\text{sol}$, but its spread of $1.1g$ allows two pairs in part of the state, so the detector should approach $\langle Q_\text{sol}\rangle$ to the extent that single pairs dominate. In Figure~\ref{fig:walls}(a), with the $gT=60$ cutoff, the detector integral at $\theta = \pi$ has reached $84\%$ of $|\langle Q_\text{sol}\rangle|$.
 
In the $\SU(2)+\bm{5}$ theory, when we start in the $(\bm{1},\bm{4})$ vacuum (for $m\geq 0$, for which it is the true vacuum), we see a clear peak in the detector signaling soliton-antisoliton production when $m = 0$. At our cutoff of $gT=30$, the detector has only reached $\approx -0.6g$, whereas based on the expectation values calculated in Ref.~\cite{Dempsey:2026hlf} it could reach $\approx -1.2g$. However, in this case the injected energy is $\mathcal{E}_\text{kick}\approx 10g$, well above the kinematic threshold $2M_\text{sol} \approx 3.4g$, and so even in the $(\bm{1},\bm{4})$ vacuum we can have products other than a soliton-antisoliton pair; it is thus not clear \emph{a priori} what value the detector integral should approach as we take $gT\to\infty$. Similarly, when we start in the $(\bm{3},\bm{2})$ vacuum, there are particles degenerate with the solitons and the kick can produce pairs of these as well (see App.~\ref{app:walls}); this explains the less prominent peak in the detector integral.
 
Using the values quoted above, we can also use Eqs.~\eqref{eq:schwinger_lmax} and \eqref{eq:mass_tension} to estimate that we should see a signal in a detector at $gr\simeq 12.5$ out to $|m|\simeq 0.2g$, consistent with the wide peak in Fig.~\ref{fig:walls}(b).
 
\subsection{Fractional soliton charge}\label{sec:fraction}
 
In Eq.~\eqref{eq:kink-charge}, we give the expectation value of the charge of a soliton. At an intermediate coupling, this expectation value is fractional. It is natural to ask whether this fractional value arises from averaging over soliton states with different integer charges attained with various probabilities, or whether a measurement of the charge of a single soliton can return the fractional value.
 
Charge fractionalization in solitons has a long history~\cite{Jackiw:1975fn}, especially in the context of solitons in polyacetylene~\cite{Su:1979ua}, which carry fractional fermion number~\cite{Jackiw:1981wc}. The meaning of the fractional charge depends on how the charge is measured~\cite{Kivelson:1982ks,Rajaraman:1982xf,Bell:1982sb,Jackiw:1983uf}. We can distinguish the two possibilities above by comparing the mean of the squared charge with the square of the mean charge, since their difference is the variance across events.
 
To express this criterion in detector language, consider a single soliton moving to the right past a charge detector at $x=r$. The charge that flows through this point between $t=0$ and $t=T$ satisfies the operator identity $\mathcal D_{\mathcal Q_V,R}(r,T)=E(r,0)-E(r,T)$, as explained in Appendix~\ref{app:lattice}. A detector at a single point fluctuates strongly: even in the vacuum, the electric field at a point has fluctuations that are logarithmically divergent in the continuum. In analogy to the sampling functions of~\cite{Kivelson:1982ks}, we therefore average the detector over a region of size $\ell$:
\begin{equation}
\begin{split}
    \mathcal D_\ell(r,T)&\equiv\int dx\,f_\ell(x-r)\,\mathcal D_{\mathcal Q_V,R}(x,T)\\
    &=\overline{E}_\ell(r,0)-\overline{E}_\ell(r,T)\,,\\
    \overline{E}_\ell(r,t)&\equiv\int dx\,f_\ell(x-r)\,E(t,x)\,,
\end{split}
    \label{eq:app-charge-smeared}
\end{equation}
where $f_\ell$ is a normalized Gaussian of width $\ell$. When the soliton starts far to the left of the detector and ends far to the right of it, so that the detector region is in a vacuum at both $t=0$ and $t=T$, the expectation value $\langle\mathcal D_\ell(r,T)\rangle=\langle Q_\text{sol}\rangle$ is independent of $\ell$. The sharpness of the reading is measured by the higher moments: if $\mathcal D_\ell$ has a sharp value, then $\langle\mathcal D_\ell^n\rangle=\langle\mathcal D_\ell\rangle^n$. The higher moments are sums of time-ordered and out-of-time-order correlators of $\overline{E}_\ell$, which for $n\le3$ we compute with just three time evolutions (Appendix~\ref{app:charge}).
 
In Fig.~\ref{fig:walls}(c), for a soliton wavepacket at $\theta=\pi$ and $m/g=0.5$ (Appendix~\ref{app:charge}), we see how the detector moments depend on the smearing width $\ell$. The one-point function is equal to $\langle Q_\text{sol}\rangle$ for any width, while $\langle \mathcal{D}_\ell^n\rangle$ approaches $\langle Q_\text{sol}\rangle^n$ as $\ell\to\infty$. This answers the question posed at the start of this subsection. If each soliton carried an integer charge, the variance $\langle\mathcal D_\ell^2\rangle-\langle\mathcal D_\ell\rangle^2$ of a wide detector could not fall below $\langle Q_\text{sol}\rangle(1-\langle Q_\text{sol}\rangle)\approx0.13$, the smallest variance of any distribution of integers with mean $\langle Q_\text{sol}\rangle\approx0.84$. Instead, the variance falls steadily with $\ell$, to about $0.005$ at $g\ell=16$. The fractional charge is thus a property of each soliton rather than an average over events: as the detector averages over more correlation lengths, the charge it records in every event approaches $\langle Q_\text{sol}\rangle$, just as for the fractional charges of~\cite{Kivelson:1982ks,Rajaraman:1982xf,Bell:1982sb,Jackiw:1983uf}.
 
\section{Conclusion}

Even with only two directions from which to measure, an observer can study the confining dynamics of a gauge theory from the energy and charge that reach detectors. After quenching with a pair of probe charges, the injected energy that never reaches detectors measures the static potential between the probes, and its derivative with respect to the probe separation $L$ gives the string tension.  In another setup, after acting with a local operator, a detector can assess whether the spectrum contains solitonic states between degenerate vacua. Finally, a smeared charge detector shows that the fractional charge of a soliton in the Schwinger model is carried by each soliton, not only on average.

More broadly, we have demonstrated two points: detector operators can probe confining dynamics, and numerical simulations with Hamiltonian lattice gauge theory can estimate expectation values or correlators of these operators. Both developments point towards a broader program of connecting detector correlators with properties of interest in quantum field theories, and then simulating experiments in which an observer infers those properties using only outgoing fluxes. Detectors, it turns out, are all you need!
 
\begin{acknowledgments}
RD is supported by a Pappalardo Fellowship in Physics at MIT. KL is supported by the Laboratory Directed Research and Development program of Argonne National Laboratory under U.S. Department of Energy Contract No. DE-AC02-06CH11357. Computations were performed on the Engaging cluster managed by the MIT Office of Research Computing and Data, and on the Improv cluster at the Laboratory Computing Resource Center, Argonne National Laboratory. 
 
We acknowledge the use of Claude Opus 5.5 to help set up and run the real-time simulations, generate figures, and edit the text.
\end{acknowledgments}

\bibliographystyle{apsrev4-1}
\bibliography{one_dim_coll}
 
\newpage
\onecolumngrid
\section*{End Matter}\phantomsection\label{sec:endmatter}
\twocolumngrid
 
At $m=0$ the Schwinger model is exactly solvable~\cite{Schwinger:1962tp,Coleman:1975pw}. The exact solution benchmarks the lattice computations of Sec.~\ref{sec:probe_tension} and allows us to investigate the limiting process of Eq.~\eqref{eq:detector-limit} beyond the reach of the lattice.
 
\begin{figure}[t]
 \centering
 \includegraphics[width=\columnwidth]{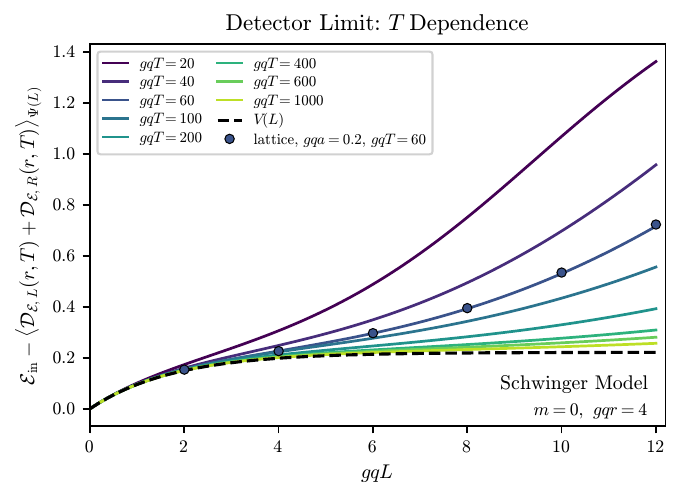}\\
 \includegraphics[width=\columnwidth]{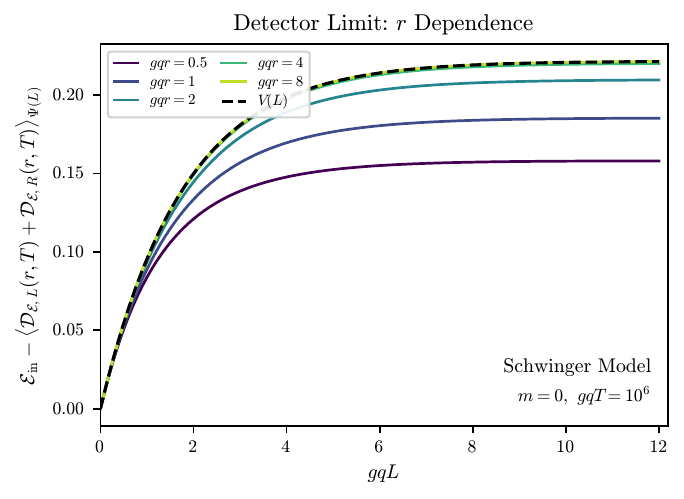}
  \caption{The potential between the probes in the massless Schwinger model, as estimated from the detector readout $\mathcal{E}_{\rm in}-\langle\mathcal{D}_{\mathcal{E},L}+\mathcal{D}_{\mathcal{E},R}\rangle_{\Psi(L)}$ in the setup of Section~\ref{sec:probe_tension} with detectors a finite distance $r-L/2$ outside the probes and integration time $T$ (colored lines), compared with the exact result (black dashed line). Both come from integrating the exact $\langle T^{01}(r,t)\rangle$. In (a), we increase $T$ at fixed $r-L/2=4/(gq)$, and the points are the lattice readouts at $gqa=0.2$ and $gqT=60$; in (b), we fix $gqT=10^6$, a proxy for the limit $T\to\infty$, and move the detectors from $0.5/(gq)$ to $8/(gq)$ outside the probes. }
 \label{fig:em-vdet}
\end{figure}

\begin{figure*}[t]
 \centering
 \includegraphics[width=1.03\linewidth]{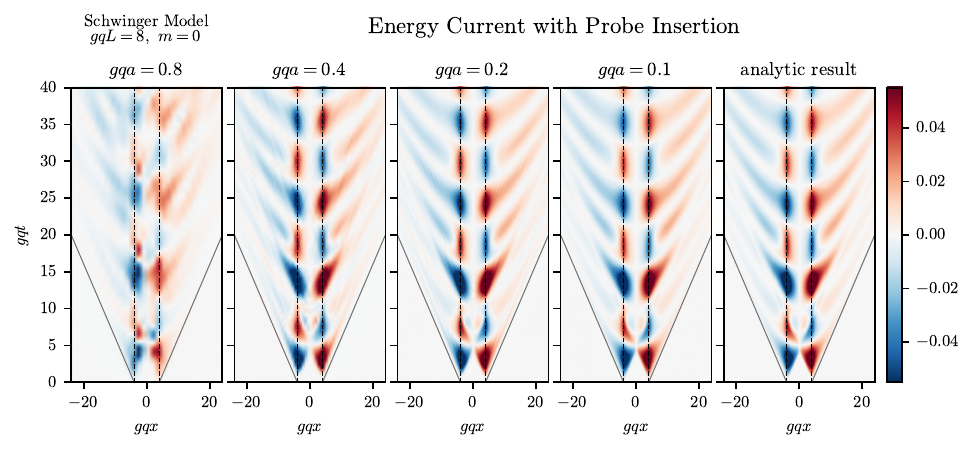}
 \caption{The energy current $\langle T^{01}(x,t)\rangle$ after the probe quench in the massless Schwinger model at $gqL=8$, on the lattice at $gqa=0.8$, 0.4, 0.2 and 0.1 and in the continuum, Eq.~\eqref{eq:t01_sol}, in units of $(gq)^2$. The dashed lines mark the probes and the grey lines their light cones. We see the lattice simulation converging quickly to the analytic result as we decrease the lattice spacing.}
 \label{fig:em-maps}
\end{figure*}
 
\begin{figure}[t]
 \centering
 \includegraphics[width=\columnwidth]{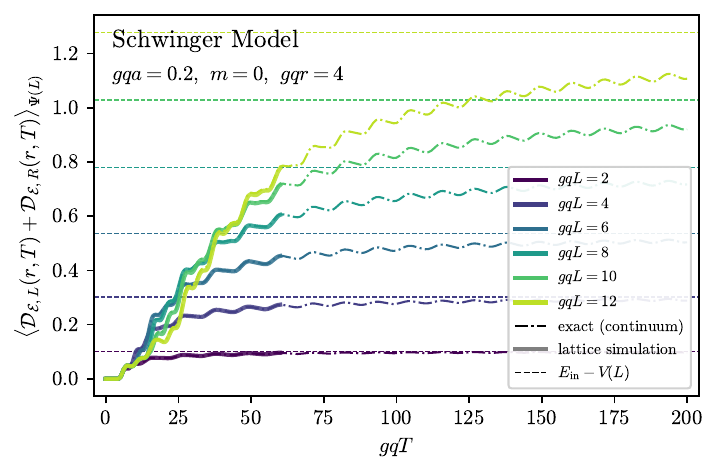}
 \caption{The energy $\langle\mathcal{D}_{\mathcal{E},L}+\mathcal{D}_{\mathcal{E},R}\rangle$ collected after the probe quench in the massless Schwinger model with $q = 2$ and $Q=1$, in units of $gq$, with the detectors placed $4/(gq)$ outside the probes, for $gqL=2$ to 12. The solid lines show the detector readouts on the lattice (with $gqa=0.2$) up to $gqT=60$, and the dash-dotted lines extend these up to $gqT=200$ using the exact solution. Dashed lines show the asymptotic values derived from the exact solution. }
 \label{fig:em-erad}
\end{figure}
 
\textbf{\emph{Exact solution.}} The massless Schwinger model \cite{Schwinger:1962tp} with a fermion of charge $q$ is dual to a theory of a free massive boson, \begin{align}S_b=\int d^2x\,\big[\frac{1}{2}(\partial_\mu\phi)(\partial^\mu\phi)-\frac{1}{2}M^2\phi^2\big]\,.
\end{align} 
Here $M=gq/\sqrt\pi$ is the boson mass. The bosonization dictionary relates the vector current to the derivative of the scalar field, $j_V^\mu=\bar\psi\gamma^\mu\psi\leftrightarrow\epsilon^{\mu\nu}\partial_\nu\phi/\sqrt\pi$. Comparing its time component with the Gauss law $\partial_xE=q\,j_V^0$, we identify $E=(M/g)\phi$, up to a constant background field. At $m=0$ this constant background, which distinguishes the $q$ sectors of the charge-$q$ Schwinger model, can be absorbed into a shift of $\phi$; then $E=(M/g)\phi$ in each superselection sector $0,1,\ldots,q-1$. Since the expectation value of $E$ vanishes in any non-degenerate vacuum as a consequence of charge conjugation, this choice sets $\langle\phi\rangle=0$.
 
In the setup of Sec.~\ref{sec:probe_tension}, we set $q = 2$ and quench the system at $t = 0$ by inserting external probe charges $\pm Q$, with $Q=1$ in our case, fixed at positions $\pm L/2$. This decreases the electric field between the probes by $Q$, which replaces $\phi$ by $\phi-(gQ/M)\chi$ in the mass term, with $\chi(x)\equiv\Theta(L/2-|x|)$. The energy density and energy current are
\begin{align}
\label{eq:t00}
    T^{00} &= \frac{1}{2}\Pi^2 + \frac{1}{2}(\partial_x \phi)^2 + \frac{1}{2}M^2 (\phi - (gQ/M)\chi)^2,\\
    T^{01} &= -\Pi\, \partial_x\phi,\label{eq:t01_def}
\end{align}
where $\Pi = \partial_t\phi$. At $t=0$ we start in $\ket{\Omega_1}$, the vacuum of sector 1 before the quench, with $\langle\phi\rangle_{\Omega_1}=\langle\Pi\rangle_{\Omega_1}=0$. Eq.~\eqref{eq:t00} thus gives an injected energy of
\begin{equation}\label{eq:initial_energy}
    \mathcal{E}_{\rm in}(L) = \frac{g^2 Q^2}{2}L,
\end{equation}
as in Eq.~\eqref{eq:ein}.
 
After the quench, the Heisenberg equation for $\phi$ gives $(\partial_t^2-\partial_x^2+M^2)\phi=QMg\chi(x)\Theta(t)$. Since this is linear, $\phi$ is the unquenched field plus a $c$-number response to the source, and this response determines $\langle T^{01}\rangle$. The retarded Green's function for $\partial_t^2 - \partial_x^2 + M^2$ is $G(x,t)=\frac{1}{2}\Theta(t-|x|)J_0(M\sqrt{t^2-x^2})$. Integrating $G$ against the source gives the classical responses of $\Pi$ and $\partial_x\phi$, and by Eq.~\eqref{eq:t01_def} the mean energy current in the state $\ket{\Psi(L;t)}=e^{-iH_\text{quench}(L)\,t}\ket{\Omega_1}$ of Eq.~\eqref{eq:probe-state} is their product,
\begin{equation}
 \braket{\Psi(L;t)|T^{01}(x)|\Psi(L;t)}=-\langle\Pi(x,t)\rangle_{\Omega_1}\,\langle\partial_x\phi(x,t)\rangle_{\Omega_1}.
 \label{eq:t01_sol}
\end{equation}
At late times with fixed $x$, $\langle\phi(x,t)\rangle_{\Omega_1}$ relaxes to the static screening cloud
\begin{equation}\label{eq:screening_cloud}
    \phi_s(x)=(gQ/2)\int_{-L/2}^{L/2}dx'\,e^{-M|x-x'|}.
\end{equation}
 
\textbf{\emph{Detector limits.}} Integrating Eq.~\eqref{eq:t01_sol} over all times at a fixed detector position $r>L/2$ gives
\begin{align}
    &\langle\mathcal{D}_{\mathcal{E},R}(r,\infty)\rangle_{\Psi(L)}=\int_0^\infty dt\,\langle T^{01}(r,t)\rangle_{\Psi(L)}\notag \\
    &= \frac{g^2 Q^2}{4}\left(L - \frac{1-e^{-ML}}{M}\right) + \frac{g^2 Q^2}{2M}\sinh^2(ML/2)\,e^{-2Mr}.
    \label{eq:em-det-integral}
\end{align}
The second term can be interpreted as the energy that flows outward to form the part of the late-time screening cloud around the right probe that lies beyond the detector, so it decays exponentially with $r$. The first term is the energy that radiates off to infinity, and it is all that survives in the detector limit $r\to\infty$.
 
In the limits of Eq.~\eqref{eq:detector-limit} the energy partition is therefore
\begin{align}
 V(L)&=\frac{g^2Q^2}{2M}\big(1-e^{-ML}\big),\label{eq:exact-static}\\
 \langle\mathcal{D}_{\mathcal{E},L}+\mathcal{D}_{\mathcal{E},R}\rangle_{\Psi(L)}&=\frac{g^2Q^2}{2}\Big[L-\frac{1-e^{-ML}}{M}\Big],
 \label{eq:exact-rad}
\end{align}
with $\mathcal{E}_{\rm in}(L)=g^2Q^2L/2$, so that $\mathcal{E}_{\rm trap}=0$ in Eq.~\eqref{eq:balance}: all the injected energy beyond the two screening clouds radiates. The readout $\mathcal{E}_{\rm in}(L)-\langle\mathcal{D}_{\mathcal{E},L}+\mathcal{D}_{\mathcal{E},R}\rangle_{\Psi(L)}(r,T)$ thus equals $V(L)$ in the detector limits. The energy $V(L)$ is the difference in Eq.~\eqref{eq:static}; the ground state energy of the quenched Hamiltonian arises from the screening cloud profile in Eq.~\eqref{eq:screening_cloud}.
 
For a detector at finite position $r$, the detectors also count the parts of the clouds beyond them as collected energy, so the readout falls below $V(L)$ by twice the cloud term of Eq.~\eqref{eq:em-det-integral} (Fig.~\ref{fig:em-vdet}(b)). This shortfall decays exponentially as the detectors move away from the probes; it is $16\%$ of $V(L)$ at $1/(gq)$, inside the clouds, but falls to $0.5\%$ of $V(L)$ at large $L$ for detectors $4/(gq)$ outside them.
 
A detector integrated only up to finite $T$ will miss energy still traveling to it. The inner limit of Eq.~\eqref{eq:detector-limit}, $T\to\infty$ at fixed $r$, is slow to converge (Fig.~\ref{fig:em-vdet}(a)) because some of the energy is carried by bosons arbitrarily close to rest. At late times, $T\gg Mr(r+L)$, integrating Eq.~\eqref{eq:t01_sol} from $T$ to $\infty$ gives the energy still to arrive at the detectors,
\begin{align}
 &\langle\mathcal{D}_{\mathcal{E},L}\!+\!\mathcal{D}_{\mathcal{E},R}\rangle_{\Psi(L)}(r,\infty)-\langle\mathcal{D}_{\mathcal{E},L}\!+\!\mathcal{D}_{\mathcal{E},R}\rangle_{\Psi(L)}(r,T)\notag\\
 &\ \ \simeq\frac{g^2Q^2L\big(1-e^{-ML}\big)}{\sqrt{2\pi MT}\,e^{M(r-L/2)}}\cos\Big(MT+\frac{\pi}{4}-\frac{Mr^2}{2T}\Big)\notag \\
 &\quad\quad+\frac{g^2Q^2L^2Mr}{2\pi T} + \mathcal{O}(g^2 Q^2 L/(MT)^{3/2});
 \label{eq:em-tail}
\end{align}
the sub-leading contributions are over 100 times smaller than the leading terms for $gqT\gtrsim200$ and $1\le gqL\le12$. The first term is the `cross term' between the field ringing at the detector and the tail of the cloud there, and the second term is the energy of the slow bosons (i.e., with speeds below $r/T$) still on their way. Since the second term grows as $L^2r$, longer strings need much longer collection: with the detectors $4/(gq)$ outside the probes, the readout at $gqT=1000$ is within $1.5\%$ of $V(L)$ for $gqL\le4$ but $16\%$ above it at $gqL=12$ (Fig.~\ref{fig:em-vdet}(a)). 
 
\textbf{\emph{Comparison to lattice simulations.}} Figure~\ref{fig:em-maps} compares the lattice and exact energy currents at $gqL=8$. As the interval rings with the boson period $2\pi/M\simeq11.1/(gq)$, each probe sends pulses of radiation into its light cone. At coarse spacing $gqa=0.8$, the lattice map is visibly distorted, whereas at $gqa=0.2$ and 0.1 it is indistinguishable by eye from the analytic results. We can also see this in the energy detector integral as a function of its upper limit $T$ (Fig.~\ref{fig:em-erad}): at $gqa = 0.2$, the lattice measurement closely follows the detailed oscillatory pattern of the exact result, agreeing to within $1\%$ at $gqT=60$. This is a strong check of the procedure we use to calculate detector integrals for Fig.~\ref{fig:tension}(a).
 
\clearpage
\onecolumngrid
\section*{Supplemental Material}
\twocolumngrid
\appendix
\providecommand{\figplaceholder}[2]{\fbox{\parbox[c][#1][c]{0.96\linewidth}{\centering\small #2}}}
 
\section{Lattice models and simulation details}\label{app:lattice}
 
For our simulations of the Schwinger model, we use the Banks-Kogut-Susskind Hamiltonian \cite{Banks:1975gq}, modified with the standard mass shift \cite{Dempsey:2022nys}. There are many examples of real-time simulations of the lattice Schwinger model in the literature \cite{Hebenstreit:2013baa,Buyens:2013yza,Rico:2013qya,Pichler:2015yqa,Buyens:2016hhu,Brenes:2017wzd,Zache:2018cqq,Chanda:2019fiu,Rigobello:2021fxw,Florio:2023dke,Belyansky:2023rgh,Lee:2023urk,Papaefstathiou:2024zsu,Florio:2024aix,Grieninger:2026bdq,Dempsey:2026yut}, but the specific tensor network construction (link-enhanced matrix product operators, or LEMPOs) we use was introduced recently in \cite{Dempsey:2025wia}.
 
For simulating the $\SU(2)+\mathbf{3}$ (adjoint) theory, we use the lattice Hamiltonian introduced in \cite{Dempsey:2023fvm,Dempsey:2024alw}; for the $\SU(2)+\mathbf{5}$ theory, we use the closely related setup described in \cite{Dempsey:2026hlf}. This paper contains the first real-time simulations of both of these theories (see \cite{Kuhn:2015zqa,Barata:2025rjb,Gupta:2026tcg} for work with fundamental matter).
 
These theories have all been studied in recent literature \cite{Dempsey:2025wia,Komargodski:2020mxz,Dempsey:2026hlf,Cordova:2024nux}, especially in work developing non-perturbative methods to constrain their behavior at strong coupling \cite{Delmastro:2021otj,Komargodski:2020mxz,Cordova:2024nux}. In particular, recent advances in combining tensor-network methods with Hamiltonian lattice gauge theory have transformed the numerical study of non-perturbative gauge dynamics~\cite{Banuls:2019bmf}. These methods enable precision calculations of vacua and excitation spectra \cite{Dempsey:2025wia,Dempsey:2026hlf}, as well as studies of static screening~\cite{Buyens:2015tea,Grieninger:2026fcr} and real-time string breaking~\cite{Pichler:2015yqa,Dempsey:2026yut}. Approaches to detector correlators have also been developed using tensor networks~\cite{Barata:2024apg,Barata:2026aoq} and other Hamiltonian lattice methods~\cite{Lee:2024jnt,Cao:2026nyj,Barata:2025jhd}.
 
\subsection{Lattice Hamiltonians}
 
The Schwinger-model Hamiltonian before the quench of Section~\ref{sec:probe_tension} is
\begin{equation}
 H=\int dx\,\Bigl[\frac{g^2}{2}E^2+\bar\psi\bigl(-i\gamma^1D_1+m\bigr)\psi\Bigr],
 \label{eq:H}
\end{equation}
with $D_1$ the covariant derivative of the charge-$q$ fermion and $E$ fixed by Gauss's law, $\partial_xE=q\,j_V^0$, with $j_V^\mu=\bar\psi\gamma^\mu\psi$ the vector current. For the lattice Schwinger model with dynamical charge $q$, we have complex fermions $c_n$ on each site $n$ (satisfying $\{c_m, c_n^\dagger\} = \delta_{mn}$), and $U(1)$-valued bosons $U_n$ on each link (between sites $n$ and $n+1$). The canonically conjugate operator $L_n$, satisfying $[L_m, U_n] = \delta_{mn} U_n$ and $[L_m, U_n^\dagger] = -U_n^\dagger$, is the lattice electric field operator. The lattice spacing is denoted by $a$. The lattice Schwinger model Hamiltonian is then given by \cite{Banks:1975gq,Dempsey:2022nys,Honda:2022edn}
\begin{equation}\label{eq:schwinger_hamiltonian}
\begin{split}
    H &= \frac{g^2 a}{2} \sum_n \left(L_n + \frac{\theta}{2\pi}\right)^2 \\
    &\quad{} + \left(m - \frac{q^2g^2 a}{8}\right)\sum_n (-1)^n c^\dagger_n c_n \\
    &\quad{} -\frac{i}{2a}\sum_n \left(c_n^\dagger U_n^{q} c_{n+1} + c_n (U_n^\dagger)^{q} c_{n+1}^\dagger\right).
\end{split}
\end{equation}
Note in particular the mass shift, which improves convergence of results at finite lattice spacing towards the continuum limit \cite{Dempsey:2022nys}. Gauge invariance is enforced by the Gauss law
\begin{equation}
    L_n - L_{n-1} = qQ_n,\qquad Q_n \equiv c^\dagger_n c_n - \frac{1 - (-1)^n}{2}.
\end{equation}
This is the lattice form of $\partial_xE=q\,j_V^0$, with $L_n$ the electric field on link $n$ and $Q_n$ the fermion number on site $n$. Since $Q_n$ is an integer, $L_n \bmod q$ is the same on every link and is preserved by $H$.
The probe experiment (Sec.~\ref{sec:probe_tension}) uses $q=2$ and $\theta=0$, so the two superselection sectors 0 and 1 are the states with $L_n$ taking even values or odd values, respectively. The domain wall experiment (Sec.~\ref{sec:solitons}) uses $q=1$, with $\theta$ near $\pi$.
 
For the $\SU(2)$ theories we use the staggered Hamiltonian of \cite{Dempsey:2023fvm,Dempsey:2024alw}, written for a general real representation $\lambda$ in \cite{Dempsey:2026hlf}, with $\lambda=\mathbf3$ (adjoint QCD$_2$) or $\mathbf5$. On each site $n=0,1,\ldots$ there are $\dim\lambda$ Majorana fermions $\chi^a_n$, $\{\chi^a_n,\chi^b_m\}=\delta_{nm}\delta^{ab}$, and on the link between sites $n$ and $n+1$ there is an $\SU(2)$-valued boson $U_n$, with $\lambda$-representation matrix $U^{ab}_n$ and left- and right-acting electric fields $L^A_n$, $R^A_n$ obeying
\begin{equation}
    [L^A_m, U^{ab}_n] = \delta_{mn} (T^A)^{ac} U^{cb}_n, \qquad [R^A_m, U^{ab}_n] = \delta_{mn} U^{ac}_n (T^A)^{cb},
\end{equation}
with $T^A$ the algebra generators in the representation $\lambda$.
The Hamiltonian for fermions in the representation $\lambda$ is then given by
\begin{equation}\label{eq:adjoint_hamiltonian}
    H = \sum_n\Big[\frac{g^2 a}{2}L_n^A L_n^A - \frac{i}{2}\left(a^{-1} + (-1)^n m\right) \chi^a_n U_n^{ab} \chi^b_{n+1}\Big],
\end{equation}
with the Gauss law
\begin{equation}
    L_n^A - R_{n-1}^A = Q_n^A \equiv \tfrac{1}{2}\chi^a_n T^A_{ab}\chi^b_n.
\end{equation}
 
As explained in \cite{Dempsey:2023fvm,Dempsey:2024alw,Dempsey:2026hlf}, the gauge-invariant Hilbert space can be constructed from a chain on which each site carries the $\SU(2)$ representation $R(\lambda)$, where $R(\mathbf3)=\mathbf2$ and $R(\mathbf5)=\mathbf4$. Each pair of sites also carries one color-singlet qubit~\cite{Dempsey:2026hlf}. Each link carries an irrep of $\SU(2)$, which labels the electric flux on that link. The Gauss law at site $n$ requires the irrep on link $n$ to appear in the tensor product of $R(\lambda)$ with the irrep on link $n-1$. Since $R(\lambda)$ has half-integer spin, link irreps alternate between integer and half-integer spins; the flux tube sectors $p=0,1$ have integer and half-integer spin, respectively, on the links between the two-site unit cells. 
 
The scalar density that we use in Section~\ref{sec:solitons} is
\begin{equation}\label{eq:su2_condensate}
    \mathcal O_n \equiv -\frac{i}{2a}(-1)^n\chi^a_n U^{ab}_n\chi^b_{n+1}.
\end{equation}
In the massless $\SU(2)+\mathbf5$ theory, there are two vacua in the $p=0$ flux tube sector, labeled $(\bm{1},\bm{4})$ and $(\bm{3},\bm{2})$ (see \cite{Dempsey:2026hlf}), that are degenerate in the continuum limit. They have different expectation values of $\mathcal{O}_n$~\cite{Cordova:2024nux,Dempsey:2026hlf}.
 
In practice, we represent all three Hamiltonians as LEMPOs \cite{Dempsey:2025wia}. These act on symmetric matrix product states (MPS), in which virtual spaces are graded by irreps on each link; the Gauss law holds exactly, and the set of irreps is chosen dynamically. The explicit LEMPO forms of Eqs.~\eqref{eq:schwinger_hamiltonian} and \eqref{eq:adjoint_hamiltonian} can be found in \cite{Dempsey:2025wia}.
 
\subsection{Detectors on the lattice}
 
For the Schwinger model, we build detector operators using the charge current $j_V^\mu$ and the energy current $T^{0\mu}$. In the continuum,
\begin{align}
    j_V^\mu &= \bar\psi\gamma^\mu\psi,\label{eq:continuum_charge_current} \\
    T^{00} &= \tfrac{g^2}{2}E^2 + \bar\psi\left(-i\gamma^1 D_1 + m\right)\psi, \\
    \text{and}\quad T^{01} &= -\tfrac{i}{2}\,\bar\psi\gamma^0\overleftrightarrow{D}_1\psi,
\end{align}
where $E$ is the electric field, $D_1 = \partial_1 - iqA_1$, and
$\overleftrightarrow{D}_1 = \overrightarrow{D}_1 - \overleftarrow{D}_1$. Note that in $1{+}1$ dimensions the gauge field carries no momentum, so $T^{01}$ is purely fermionic.
 
On the lattice, let $Q_n$ denote the fermion number at site $n$, and let $h_n$ denote the energy at link $n$ (including half of the on-site contributions from sites $n$ and $n+1$):
\begin{align}
    Q_n &= c^\dagger_n c_n - \frac{1-(-1)^n}{2}, \\
    h_n &= \frac{g^2 a}{2}\left(L_n + \frac{\theta}{2\pi}\right)^2+ \frac{1}{2}\left(\mu_n + \mu_{n+1}\right) \\
         &\quad - \frac{i}{2a}\left(c^\dagger_n U_n^{q} c_{n+1} + c_n (U_n^\dagger)^{q} c^\dagger_{n+1}\right),\notag
\end{align}
where
\begin{equation}
    \mu_n = \left(m-\frac{q^2g^2a}{8}\right)(-1)^n c^\dagger_n c_n.
\end{equation}
From these we can define lattice charge and energy densities,
\begin{equation}
    j^0_{V,n} = \frac{Q_n}{a}, \qquad T^{00}_n = \frac{h_n}{a},
\end{equation}
and then build the corresponding current densities by taking commutators with the Hamiltonian in Eq.~\eqref{eq:schwinger_hamiltonian}:
\begin{align}
    j^1_{V,n} &= -i\Big[H,\,{\textstyle\sum_{m\le n}}Q_m\Big]\notag\\
          &= \frac{1}{2a}\left(c^\dagger_n U_n^{q} c_{n+1} + c^\dagger_{n+1}(U_n^\dagger)^{q} c_n\right),\label{eq:lattice_j1}
    \\
    T^{01}_n &= -i\Big[H,\,{\textstyle\sum_{m<n}}h_m\Big].
\end{align}
Note that $j^1_{V,n}$ is link-centered, while $T^{01}_n$ is site-centered. Also, note that $j^1_{V,n}$ is what we would find by naively discretizing Eq.~\eqref{eq:continuum_charge_current}, while $T^{01}_n$ involves improvement terms relative to the na\"ive discretization that make the lattice energy current conserved~\cite{Lee:2024jnt}.
 
Indeed, by construction, these operators satisfy the lattice continuity equations
\begin{equation}
    \partial_t\, j^0_{V,n} = -\frac{j^1_{V,n} - j^1_{V,n-1}}{a}, \qquad
    \partial_t\, T^{00}_n = -\frac{T^{01}_{n+1} - T^{01}_n}{a}.
\end{equation}
As $a\to0$, these reduce to $\partial_\mu j_V^\mu = 0$ and $\partial_\mu T^{0\mu} = 0$.
 
For the $\SU(2)$ theories, with $h_n$ the electric term of link $n$ plus the hopping term between sites $n$ and $n+1$, the same construction gives $T^{00}_n=h_n/a$ and $T^{01}_n=-i[H,\sum_{m<n}h_m]=-i[h_n,h_{n-1}]$, obeying the same continuity equation. The topological detector of Eq.~\eqref{eq:wall-det} requires only $\langle\mathcal O(r,t)\rangle$ at $t=0$ and $t=T$; for this we use the two-site average $\frac12(\mathcal O_{n-1}+\mathcal O_n)$ of Eq.~\eqref{eq:su2_condensate}. The Schwinger charge detector has the same form: the Gauss law and current conservation give $j_V^\mu=\frac1q\epsilon^{\mu\nu}\partial_\nu E$ (with $\epsilon^{01}=1$), so $\langle\mathcal D_{\mathcal Q_V,R}(r,T)\rangle=-\frac1q\langle E(r,T)-E(r,0)\rangle$, which also holds exactly on the lattice.
 
\subsection{Real-time simulations}
 
For the soliton kick experiment we use the variational uniform matrix product state (VUMPS) algorithm~\cite{Zauner-Stauber:2017eqw} to prepare the ground state as a uniform matrix product state (uMPS); for the probe quench experiment we prepare the ground state of the finite open lattice with DMRG. In each case, a two-site update procedure dynamically adjusts the set of irreps appearing on links, so that no explicit electric field truncation is required~\cite{Dempsey:2025wia}. In the experiment of Section~\ref{sec:probe_tension}, we then quench the Hamiltonian; in the experiment of Section~\ref{sec:solitons}, we leave the Hamiltonian unchanged, but act on the ground state with a lattice version of the kick. In the Schwinger model this is $\mathcal{O}_K[f]$ of Eq.~\eqref{eq:kick-state}, with $j^1_V(x)$ replaced by the lattice current of Eq.~\eqref{eq:lattice_j1} and the integral by a weighted sum over links; in the $\SU(2)+\bm{5}$ theory it is the lattice Wilson line $(\chi_n^2)^A\,\big[U_nU_{n+1}U_{n+2}\big]^{AB}_{\bm 3}\,(\chi_{n+3}^2)^B$ between two sites three links apart, with $U_n$ in the $\bm 3$ and $(\chi_n^2)^A$ the single-site bilinear of Eq.~\eqref{eq:wilson}.
 
We perform time evolution using the two-site time-dependent variational principle (TDVP) algorithm~\cite{Haegeman:2015ezw}. After each step, we truncate to a maximum bond dimension (summed over symmetry sectors). In Section~\ref{sec:solitons}, we evolve the MPS tensors on a finite window, and formally keep semi-infinite wings of the vacuum MPS tensors on either side \cite{Milsted:2013ezd}; in Section~\ref{sec:probe_tension}, since the Hamiltonian is not translation-invariant, we truncate to a finite lattice and evolve an MPS on that lattice. Table~\ref{tab:sims} lists the lattice spacing, bond cap, time step and final time of each experiment.
 
The Wilson line operator used for the $\SU(2)+\mathbf5$ kick is
\begin{equation}\label{eq:wilson}
\begin{split}
    \mathcal{W}_{\bm{3}}(x_1,x_2) ={} &(\chi^2)^A(x_1)\,\times \\
    &\Big[\mathcal{P}\exp\Big(ig\!\int_{x_1}^{x_2}\!dx\,A_1^C(x)\,T^C_{\bm 3}\Big)\Big]^{AB}(\chi^2)^B(x_2),
\end{split}
\end{equation}
where $T^C_{\bm 3}$ are the generators in the $\bm 3$, $\mathcal{P}$ denotes path ordering, $(\chi^2)^A \equiv {C^A}_{ab} \chi^a \chi^b$ with $\chi^a$ the Majorana fermion field, and ${C^A}_{ab}$ a Clebsch-Gordan symbol for the fusion $\bm{5}\otimes\bm{5} \to \bm{3}$. We choose $\mathcal{W}_{\bm{3}}$ (as opposed to some other irrep) because in \cite{Dempsey:2026hlf}, it is shown that the two vacua are continuously connected to states in the lattice strong-coupling limit that have link irreps in the repeating patterns $(\bm{1},\bm{4})$ or $(\bm{3},\bm{2})$.

\begin{table*}[t]
\caption{\label{tab:sims}Simulation parameters. Bond caps are on the total dimension, summed over symmetry sectors. (In the probe quench experiment in the Schwinger model, some of the slower-converging points used bond caps up to 384.)}
\begin{ruledtabular}
\begin{tabular}{lllll}
 & spacing & bond cap & time step & final time \\ \hline
Probe quench, Schwinger ($q=2$) & $gqa=0.2$ & 128 & $gq\,\delta t=0.1$ & $gqT=60$ \\
Probe quench, adjoint $\SU(2)$ & $ga=0.25$ & 400 & $g\,\delta t=0.05$ & $gT=60$ \\
Current kick, Schwinger ($q=1$) & $ga=0.25$ & 512 & $g\,\delta t=0.1$ & $gT=60$ \\
Wilson line, $\SU(2)+\mathbf5$ & $ga=0.25$ & 400 & $g\,\delta t=0.1$ & $gT=30$ \\
Charge moments, Schwinger ($q=1$) & $ga=0.4$ & 48--128 & $g\,\delta t=0.1$ & $gT=53$--$134$ \\
\end{tabular}
\end{ruledtabular}
\end{table*}
 
\section{Spacetime records of the domain-wall experiment}\label{app:walls}
 
In this appendix, we show the space- and time-dependence of various expectation values in the domain-wall experiment of Section~\ref{sec:solitons}. The detectors in Figure~\ref{fig:walls} record only a flux through the point $x=r$, while these records make the mechanism behind the detector readouts directly visible: we can watch the walls leave the source, read off which vacuum they leave behind them, and, when the two vacua are not degenerate, watch them turn back.
 
For each theory we show the energy density $T^{00}$ and the energy current $T^{01}$, together with the local order parameter that distinguishes the two vacua and the conserved current built from it. In the Schwinger model, the order parameter is the electric field $E$ and the current is the vector current $j_V^1$; the two are related by $q\,j_V^1=-\partial_tE$, so that $\mathcal D_{\mathcal Q_V,R}(r,T)$ is simply the change of $-E$ at $x=r$. In $\SU(2)+\mathbf5$, the order parameter is the condensate $\tr(\bar\psi\psi)$, and the current is the topological current of Eq.~\eqref{eq:wall-current}, whose spatial component is
\begin{equation}
    j^1_{\tr(\bar\psi\psi)}=-\partial_t\tr(\bar\psi\psi)\,,
    \label{eq:app-wall-current}
\end{equation}
with $\epsilon^{01}=1$ as in Appendix~\ref{app:lattice}.
 
\begin{figure*}[t]
 \centering
 \includegraphics[width=\linewidth]{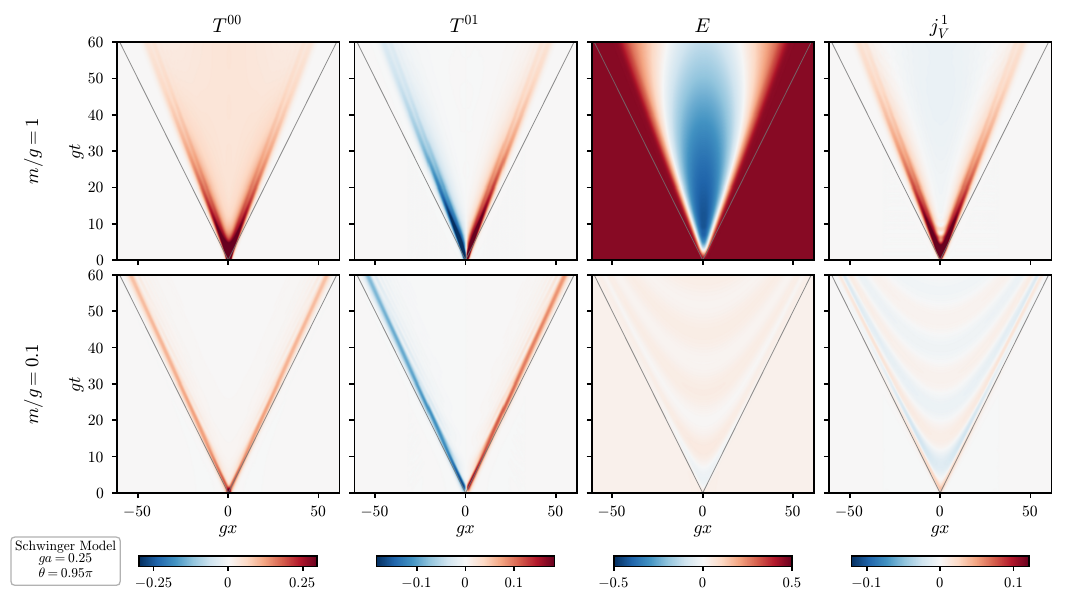}
 \caption{Expectation values over space and time after the current kick of Eq.~\eqref{eq:kick-state} in the Schwinger model with $q=1$, at $\theta=0.95\pi$ and $ga=0.25$, for $m/g=1$ (top row, above $m_c$) and $m/g=0.1$ (bottom row, below $m_c$). From left to right, the columns show the vacuum-subtracted energy density $\langle T^{00}\rangle_{\Psi_K}$, the energy current $\langle T^{01}\rangle_{\Psi_K}$, the electric field $\langle E\rangle_{\Psi_K}$, and the charge current $\langle j_V^1\rangle_{\Psi_K}$. Thin gray lines mark the light cone of the center of the kick. At $m/g=1$ the kick creates a bubble of the false vacuum whose walls carry the charge current, decelerate and turn back; at $m/g=0.1$ the electric field is disturbed only locally and no net charge leaves the source, although energy still propagates outwards.}
 \label{fig:app-kick-schwinger}
\end{figure*}
 
\subsection{Schwinger model}
Figure~\ref{fig:app-kick-schwinger} shows the current kick of Eq.~\eqref{eq:kick-state} in the charge-$1$ Schwinger model at $\theta=0.95\pi$, for one mass on either side of the endpoint $m_c\approx0.333gq$ of the first-order line. Consider first $m/g=1$ (top row), for which the theory at $\theta=\pi$ would have two degenerate vacua. At $\theta=0.95\pi$ this degeneracy is lifted, and the kick creates a bubble of the false vacuum: the electric field between the walls takes a value close to that of the other vacuum, and the charge current is concentrated on the two walls. Note that the current has the same sign on both walls, since walls of opposite charge move in opposite directions. The walls leave the source at a large fraction of the speed of light, but, since the vacuum they enclose has a higher energy density than the one outside, they decelerate and eventually turn back; behind the returning walls the charge current changes sign, and the interval of false vacuum shrinks again. 
 
We can compare the extent of the bubble with Eq.~\eqref{eq:schwinger_lmax}. With $\delta\theta=0.05\pi$, and with the values $\mathcal E_\text{kick}=3.10g$, $M_\text{sol}\approx0.85g$ and $|\langle Q_\text{sol}\rangle|=0.954$ quoted in Section~\ref{sec:solitons}, we find
\begin{equation}
    L_\text{max}\approx\frac{(3.10-1.70)\,g}{\frac{g^2}{2\pi}\,(0.954)\,(0.05\pi)}\approx\frac{59}{g}\,,
    \label{eq:app-lmax-schwinger}
\end{equation}
so that, since the bubble grows symmetrically about the source, neither wall can travel more than about $29/g$ from it. This is consistent with what we see in Fig.~\ref{fig:app-kick-schwinger}, and it shows why the charge detector at $r=30/g$ in Fig.~\ref{fig:walls}(a) records a significantly smaller value at $\theta = 0.95\pi$ than at $\theta=\pi$. 
 
At $m/g=0.1$ (bottom row), by contrast, there is no first-order transition at any value of $\theta$, and the kick can produce only neutral mesons. The injected energy still leaves the source in two sharp rays close to the light cone, while the electric field changes only locally, in faint ripples that pass over each point and leave the field at its vacuum value behind them. The charge current likewise oscillates about zero, so that no net charge reaches the detectors, in agreement with the absence of any charged asymptotic states below $m_c$.
 
\begin{figure*}[t]
 \centering
 \includegraphics[width=0.95\linewidth]{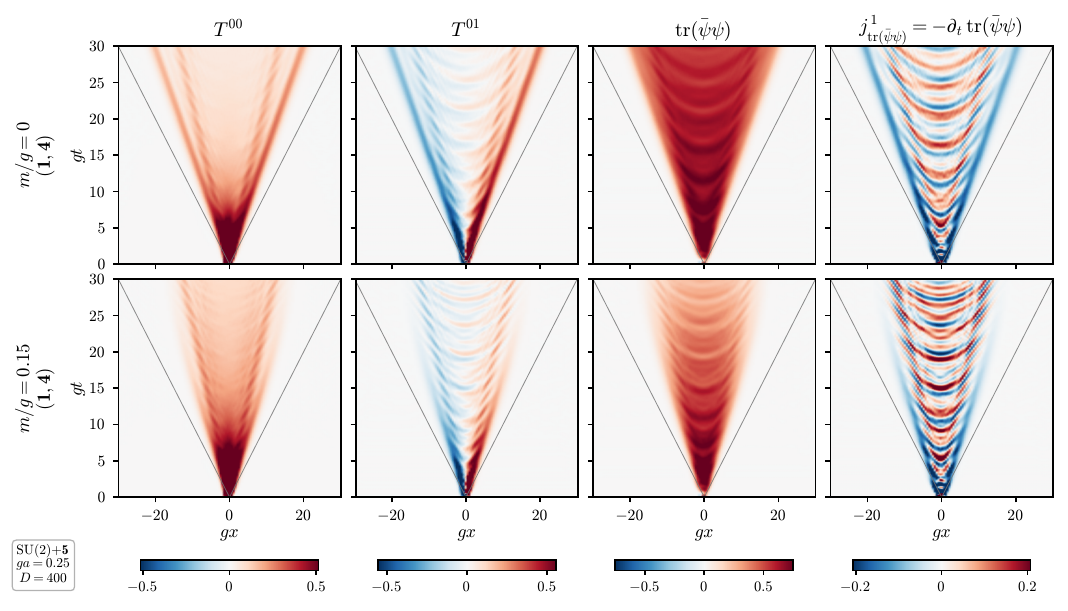}
 \caption{Expectation values over space and time after the Wilson-line excitation of Eq.~\eqref{eq:wilson} in the $\SU(2)+\mathbf5$ theory, starting in the $(\mathbf1,\mathbf4)$ vacuum of the $p=0$ flux tube sector, for $m/g=0$ (top row, degenerate vacua) and $m/g=0.15$ (bottom row, $(\mathbf1,\mathbf4)$ is the true vacuum). From left to right, the columns show the vacuum-subtracted energy density $\langle T^{00}\rangle_{\Psi_K}$, the energy current $\langle T^{01}\rangle_{\Psi_K}$, the vacuum-subtracted condensate $\langle\tr(\bar\psi\psi)\rangle_{\Psi_K}$ and the condensate current $\langle j^1_{\tr(\bar\psi\psi)}\rangle_{\Psi_K}$ of Eq.~\eqref{eq:app-wall-current}. At $m=0$ the condensate inside an expanding interval changes from its value in the $(\mathbf1,\mathbf4)$ vacuum toward its value in the $(\mathbf3,\mathbf2)$ vacuum, and the condensate current marks the edges of that interval.}
 \label{fig:app-kick-su25}
\end{figure*}
 
\subsection{$\SU(2)+\mathbf{5}$}
Figure~\ref{fig:app-kick-su25} shows the corresponding data in the $\SU(2)+\mathbf5$ theory, after the lattice Wilson-line excitation of Eq.~\eqref{eq:wilson} described in Section~\ref{sec:solitons}, acting on the $(\mathbf1,\mathbf4)$ vacuum of the $p=0$ flux tube sector. At $m=0$ (top row), the condensate inside an interval that expands from the source changes from its value in the $(\mathbf1,\mathbf4)$ vacuum toward its value in the $(\mathbf3,\mathbf2)$ vacuum, and the condensate current marks the edges of this interval, just as the charge current marks the walls in the Schwinger model. 
 
There are, however, two salient differences relative to the Schwinger model. First, the condensate inside the interval does not reach the full vacuum difference: it changes by roughly $0.6g$, about half of the difference $1.16g$ between the two vacua at $ga=0.25$. This is consistent with the observation of Section~\ref{sec:solitons} that, with $\mathcal E_\text{kick}$ well above the threshold $2M_\text{sol}\approx3.4g$, the excitation produces other states besides a single soliton-antisoliton pair, so that the probability for the interval to be in the other vacuum is less than 1.
 
Second, the effects of finite lattice spacing and bond dimension cutoff are more significant in Fig.~\ref{fig:app-kick-su25} than in Fig.~\ref{fig:app-kick-schwinger}. Because of the finite lattice spacing, excitations have dispersion relations with a maximal group velocity less than the speed of light; if the kick creates excitations with a wide distribution of momenta, we expect a caustic trajectory at that maximal velocity. We have checked that the outer and inner fronts visible at $m/g=0$ move at speeds just below the maximal group velocities of the soliton of mass $\approx\! 1.7g$ and the boson of mass $\approx\! 3.0g$, respectively (see \cite{Dempsey:2026hlf} for details of the spectrum). Thus, while these excitations would also be present in the continuum, the speeds of the fronts in Fig.~\ref{fig:app-kick-su25} are set by our lattice spacing. Additionally, bipartite entanglement entropies across cuts in the middle of the lattice show that the bond dimension cutoff becomes constraining at later times between the inner fronts, where truncation also removes energy, so the expectation values in this region should be regarded as qualitative. Near the outer fronts, and at the detector positions of Fig.~\ref{fig:walls}(b), we have checked that the truncation error is small, so the expectation values there, including the detector readouts, are quantitatively reliable.
 
At $m/g=0.15$ (bottom row), the interval of the $(\mathbf3,\mathbf2)$ vacuum is a false vacuum, with the tension of Eq.~\eqref{eq:mass_tension}. Using the condensates above, $\sigma\approx0.17g^2$, and the analog of Eq.~\eqref{eq:schwinger_lmax} gives
\begin{equation}
    L_\text{max}\approx\frac{(10-3.4)\,g}{0.17\,g^2}\approx\frac{39}{g}\,,
    \label{eq:app-lmax-su25}
\end{equation}
so that each edge can travel at most about $20/g$ from the source. In the figure the edges slow down from $gT\approx15$ onward and reach about $13/g$ by $gT=30$, within this bound. The change in the condensate value inside the interval is also noticeably weaker throughout than at $m=0$ (which Eq.~\eqref{eq:app-lmax-su25} does not account for).
 
Thus, in both theories the spacetime records support the picture behind the detector readouts of Figure~\ref{fig:walls}: when the two vacua are degenerate the excitation creates an interval of the other vacuum whose edges carry the charge, or its condensate analog, outward, while otherwise the interval is a false-vacuum bubble whose walls are confined to a finite region around the source, and which therefore registers only at detectors close enough to lie within $L_\text{max}/2$.
 
There is a physical difference between the $\SU(2)+\bm{5}$ experiment (Fig.~\ref{fig:walls}(b)) and the Schwinger model case. In the Schwinger model, at $\theta = \pi$, solitons become the lightest states, isolated from any particle-like states by a gap. Thus, it was possible to arrange the kick so that the only way for the energy to escape to infinity was in the form of solitons. By contrast, in the $\SU(2)+\bm{5}$ theory, it has been shown that the lightest solitons are degenerate with particles above the $(\bm{3},\bm{2})$ vacuum \cite{Cordova:2024nux,Dempsey:2026hlf}. This explains why we see a much less prominent detector peak when starting in the $(\bm{3},\bm{2})$ vacuum: there, it is possible for the energy to escape as particles, which do not register in the $\mathcal{D}_{\mathcal{Q}_{\tr(\bar\psi\psi)},R}$ detector.
 
\section{Fractional-charge method}\label{app:charge}
 
To motivate the smeared detector of Eq.~\eqref{eq:app-charge-smeared}, note that in the lattice Schwinger model, if we measure charge using an operator such as $\frac{1}{2}\left(L_N + L_{N+1} - (L_{-N} + L_{-N-1})\right)$, then by construction the eigenvalues are integer multiples of $\frac{1}{2}$ and a generic fractional charge must arise via averaging over identically prepared single-soliton events. However, if we replace $\tfrac12 (L_N + L_{N+1})$ and its counterpart
on the left of the soliton with electric field operators averaged over many links with a profile that is smooth on the scale of the correlation length, then the variance of each smeared field scales inversely with the width of the sampling region~\cite{Dempsey:2026yut}. Unlike the average over events, this spatial average is taken within a single event, and it suppresses the contribution of local vacuum fluctuations to the measured charge.  As the sampling width increases, the reading in each event thus becomes an accurate measurement of the charge carried by the soliton in that event.
 
To compute the higher moments of the smeared charge detector in a state $\ket{\psi}$, we write $\overline{E}_\ell(r)\equiv\int dx\,f_\ell(x-r)\,E(x)$ for the smeared field operator, so that $\overline{E}_\ell(r,t)=e^{iHt}\,\overline{E}_\ell(r)\,e^{-iHt}$, and expand $\langle\psi|(\overline{E}_\ell(r,0)-\overline{E}_\ell(r,T))^n|\psi\rangle$. This gives rise to a sum of local operator correlators, including some that are out of time order, such as $\braket{\psi|\overline{E}_\ell(r,T) \overline{E}_\ell(r,0) \overline{E}_\ell(r,T)|\psi}$. For $n\leq 3$, we can compute all these correlators by performing just three time evolutions with $U\equiv e^{-iHT}$:
\begin{equation}
\begin{aligned}
    \ket{\phi_0}&\equiv U\ket\psi\,,\qquad\ket{\phi_1}\equiv U\,\overline{E}_\ell(r)\ket\psi\,,\\
    \ket\chi&\equiv U^\dagger\,\overline{E}_\ell(r)\ket{\phi_0}=\overline{E}_\ell(r,T)\ket\psi\,.
\end{aligned}
    \label{eq:app-charge-states}
\end{equation}
The first two are evolved forward from $t=0$ to $T$, and the last backward from $T$ to $0$, starting from $\overline{E}_\ell(r)\ket{\phi_0}$. For instance, $\braket{\psi|\overline{E}_\ell(r,T) \overline{E}_\ell(r,0) \overline{E}_\ell(r,T)|\psi} = \braket{\chi|\overline{E}_\ell(r)|\chi}$, an expectation value at fixed $t=0$. Several correlators can be computed in two independent ways, for instance $\braket{\psi|\overline{E}_\ell(r,0)\,\overline{E}_\ell(r,T)|\psi}=\braket{\phi_1|\overline{E}_\ell(r)|\phi_0}=\braket{\psi|\overline{E}_\ell(r)|\chi}$, which tests the accuracy of the time evolutions.
 
\begin{figure*}[t]
 \centering
 \includegraphics[width=\linewidth]{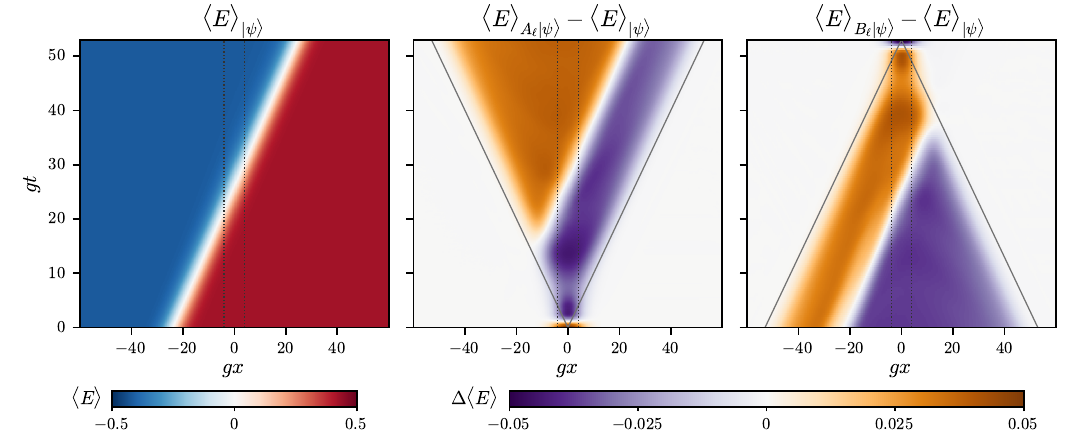}
 \caption{The electric field expectation values over space and time in the evolutions of Eq.~\eqref{eq:app-charge-states}, for a detector centered at $x=0$ and smeared over $g\ell=4$ (dotted lines at $x=\pm\ell$). On the left, we see the soliton moving from left to right across the detector. In the center and right, we see how this expectation value is altered in the evolutions producing $\ket{\phi_1}$ and $\ket{\chi}$ respectively. Thin gray lines mark the light cone of the center of the detector at the time of each insertion.}
 \label{fig:app-charge-runs}
\end{figure*}
 
For Fig.~\ref{fig:walls}(c), we work at $\theta=\pi$ and $m/g=0.5$, and prepare a wavepacket of the soliton quasiparticle~\cite{Haegeman:2011lcd} in the reflection-symmetric gauge of~\cite{Milsted:2020jmf}, with momentum $p=0.6g$ and width $4/g$ (see \cite{Dempsey:2026yut} for details on fixing the momentum). The wavepacket starts to the left of the detector and moves through it to the right.
 
In Fig.~\ref{fig:app-charge-runs}, we see the trajectory of the soliton through the electric field expectation value, as well as how this expectation value is modified by the insertion of the smeared electric field operator at $t=0$ or $t=T$. Inside the light cone of each insertion, the field moves toward its value in the other vacuum, by a few percent of the difference between the two vacua, on either side of the soliton. That is, the smeared insertion creates, with a small amplitude, a bubble of the other vacuum whose walls move outward close to the speed of light (cf.~Sec.~\ref{sec:solitons}).
 
Lastly, we note that, by charge conservation, these moments also determine two-point correlations between detectors. For example, the kick of Sec.~\ref{sec:solitons} at $\theta=\pi$ can produce a single soliton-antisoliton pair from a neutral state; for such a pair, once both have passed smeared detectors at $x=\pm r$, the left and right readings are opposite up to fluctuations that vanish as $\ell\to\infty$, and $\langle\mathcal D_{\mathcal Q_V,L}\,\mathcal D_{\mathcal Q_V,R}\rangle\to-\langle\mathcal D_{\mathcal Q_V,R}^2\rangle$.

\section{Trapped energy, convergence, and error estimates}\label{app:convergence}
 
\textbf{\emph{Choice of sectors.}} For $m>0$, the lightest particle over $\ket{\Omega_0}$ is heavier than that over $\ket{\Omega_1}$ (for the Schwinger model this follows perturbatively in $m$~\cite{Adam:1995us}; the ordering is also seen at finite $m$ in both models, see Figs.~4 and 7 of \cite{Dempsey:2025wia}). So, if we had $\ket{\Omega_1}$ between the probes, we could have energy trapped in the form of those light excitations that kinematically cannot propagate out into $\ket{\Omega_0}$. But, with the reverse configuration this is not the case, and so we expect trapped energy to be localized in the vicinity of the probes.
 
Better yet, in several cases we find that $\mathcal{E}_\text{trap}$ is small. Indeed, at late times, the part of $\ket{\Psi(L)}$ in the continuous spectrum of
$H_\text{quench}(L)$ will disperse and pass through detectors, so $\mathcal{E}_\text{trap}$ comes from the overlap of $\ket{\Psi(L)}$ with bound states above the ground state and below the lightest state in $\ket{\Omega_1}$. If there are no such states, then there can be no trapped energy; this occurs in the massless Schwinger model, for which $H_\text{quench}$ is unitarily equivalent to $H$ up to a constant (\hyperref[sec:endmatter]{End Matter}). Second,
$\mathcal{E}_{\rm trap}$ shrinks as the gap above $\ket{\Omega_1}$ shrinks; this occurs in the massive Schwinger model as we approach $m\to m_c \approx 0.333gq$, and in adjoint $\SU(2)$
as we approach the supersymmetric mass $m=g\sqrt{1/\pi} \approx 0.564g$ at which there is a gapless Goldstino~\cite{Dempsey:2025wia,Dempsey:2023fvm,Klebanov:2025mbu}.
 
We also saw in Fig.~\ref{fig:tension} that the detectors converge more slowly in time for smaller values of $m$ and/or larger values of $L$. We can explain this trend as follows. When we insert the probes, we have energy stored in the string between them, and that energy can escape as outward-moving particles. When $L$ is larger, more of the string energy winds up in slow-moving particles, which take a long time to reach the detectors. That slowness is helped somewhat at larger values of $m$, for which the lightest particle in the middle $\ket{\Omega_0}$ region is much heavier than the lightest particle outside in $\ket{\Omega_1}$; this means that when one of the slow-moving particles crosses a probe, there is some amplitude for it to become a lighter particle moving much faster. 
 
\textbf{\emph{Estimation of errors.}} In Fig.~\ref{fig:tension}, error bars on the purple diamonds are extrapolation error, including the spread under changes of
fit window and an added $1/T^2$ term. Error bars on the other points are estimated using the energy lost to the bond-dimension truncation by the readout time, $|\langle H\rangle_T-\langle H\rangle_0|$. Truncation removes energy and lowers the collected energy, so the error bars are one-sided, extending below each point. Dashed lines are linear fits with the slope fixed to be the string tension from DMRG (given in the legend, computed at the same lattice spacing as the simulations), but the offset fit to a subset of the detector readout points, showing the effect of trapped energy.
 
\textbf{\emph{String-tension fits.}} Table~\ref{tab:sigma} compares string tensions estimated from fits of the readouts of Fig.~\ref{fig:tension} with the DMRG tensions. 
 
\begin{table}[t]
\caption{\label{tab:sigma}String tensions from free-slope fits of $-\sigma L+y$ to the filled points of Fig.~\ref{fig:tension} on the linear part of $V(L)$: the readouts at the end of the runs, $\sigma_{\rm det}(T)$, and extrapolated to $T\to\infty$ (Sec.~\ref{sec:probe_tension}), $\sigma_{\rm det}(\infty)$, against $\sigma_{\rm DMRG}$ from vacuum energies at the same lattice spacing. At $m=0$, $\sigma_{\rm det}(\infty)$ is from the large-$L$ slope of the extrapolated readouts; it bounds $|\sigma|<0.02\,(gq)^2$ and $|\sigma|<0.08\,g^2$ at two standard deviations. Units: $(gq)^2$ (Schwinger), $g^2$ (adjoint $\SU(2)$).}
\begin{ruledtabular}
\begin{tabular}{lllll}
 theory & $m$ & $\sigma_{\rm DMRG}$ & $\sigma_{\rm det}(T)$ & $\sigma_{\rm det}(\infty)$ \\ \hline
 Schwinger ($q=2$) & $0$ & $0$ & --- & $-0.009\pm0.005$ \\
  & $0.1gq$ & $0.0316$ & $0.0292$ & $0.041\pm0.025$ \\
  & $0.2gq$ & $0.0611$ & $0.0589$ & $0.073\pm0.018$ \\
 adjoint $\SU(2)$ & $0$ & $0$ & --- & $-0.01\pm0.03$ \\
  & $0.2g$ & $0.131$ & $0.117$ & $0.144\pm0.061$ \\
  & $0.3g$ & $0.191$ & $0.184$ & $0.195\pm0.037$ \\
  & $0.4g$ & $0.245$ & $0.231$ & $0.246\pm0.040$ \\
\end{tabular}
\end{ruledtabular}
\end{table}
 
\end{document}